\pdfoutput=1
\documentclass{article}
\usepackage{arxiv}
\usepackage[T1]{fontenc}
\usepackage[utf8]{inputenc}
\usepackage{microtype}
\usepackage{amsmath,amssymb}
\usepackage{booktabs,tabularx,array}
\usepackage{graphicx}
\usepackage{xcolor}
\usepackage[numbers,sort&compress]{natbib}
\usepackage[colorlinks=true,linkcolor=blue!50!black,citecolor=blue!50!black,urlcolor=blue!50!black]{hyperref}
\usepackage{orcidlink}
\renewcommand{\undertitle}{A Preprint}
\renewcommand{\headeright}{A Preprint}
\providecommand{\Description}[1]{}
\renewcommand{\shorttitle}{What Should Students of Machine Learning Still Learn?}

\title{What Should Students of\\ Machine Learning Still Learn?}
\author{J\"org Frochte\,\orcidlink{0000-0002-5908-5649}\\
  Bochum University of Applied Sciences\\
  \texttt{joerg.frochte@hs-bochum.de}}
\date{}

\begin{document}
\maketitle
\setlength{\headheight}{22.4pt}

\begin{abstract}
Introductory courses in machine learning were designed for a time in
which students applied, and in part implemented, methods themselves.
Since 2025, AI agents can carry out this work on their own. In this
position paper we argue that understanding stays, producing shrinks and
judging grows, where judging comprises setting the goal of an analysis,
checking its result and answering for it. To see where courses start
from, we carried out a census of 224 introductory modules on machine
learning and artificial intelligence at 134 public institutions in
Germany, as an example of the European Higher Education Area, as their
handbooks described them before agents became available. In 59\,\% of
the modules that state a product as an aim, no outcome asks for evaluating or interpreting a result. The comparison with a naive baseline is named as an outcome in no module, and deriving the goal of an analysis in 15\,\% of the programmes. A quarter of the modules require no practical work that students have to pass.
For practical work we derive five principles, among them that the
university provides the same agent to all students and that passing
depends on a discussion without it, in which the student shows
\emph{answerability}, the ability to answer for the result.
\end{abstract}


\section{Introduction}

Since coding agents such as Claude Code and Codex CLI appeared in 2025,
an AI agent can carry out a machine-learning task on its own. By an agent
we mean a system in which a language model plans a task and carries it
out in many steps, and in which it uses tools such as a shell and a
Python interpreter to do so. Given a task description and a data
directory, an agent cleans the data, applies a method, tunes and trains a
model and reports the result, and in a benchmark of Kaggle competitions in machine learning the best agent reached the level of a medal in about one
sixth of them \cite{chan2024}. Introductory courses on machine learning
(ML) in Bachelor programmes were designed for students who do this work
themselves. In a lecture they learn how a canon of methods works, such as
linear regression, decision trees, support vector machines and k-means,
and in exercises or labs they apply these methods to data and, in part of
the courses, implement them. Applying methods is the aim that these
courses name most often, as the census in Sec.~\ref{sec:census} shows,
and it is the part of the work that the agent now supplies. In the Stack
Overflow Developer Survey of 2025, 31\,\% of the developers who answered
used agents at work and a further 17\,\% planned to
\cite{stackoverflow2025}. We expect that most graduates of ML programmes
will work with agents of this kind. The question is therefore which
competences an introductory course should build when a tool supplies the
application of the methods.

What an agent delivers is, however, not necessarily right. A model is scored on test data that are held back from its training. If information about these data reaches the training, an error known as leakage, the model is scored on data that it has in effect already seen. In a study of agents on data-science tasks, leakage went together with better scores \cite{li2026}, so that the error makes the result look good. We
argue in Sec.~\ref{sec:change} that three tasks remain with a person:
setting the goal of the analysis, checking whether the result can be
right, and answering for the result to those who rely on it. In this
paper we call these three tasks together \emph{judging}. Our position is
that understanding stays, producing shrinks and judging grows.

If a course is to prepare students for judging, one has to know where it
starts from. What has to change can only be assessed against courses that
were designed for work without agents. We therefore carried out a census
of the introductory modules on ML and AI in Bachelor programmes as their
handbooks described them before agents became available, taking Germany
as an example of a system in the European Higher Education Area. Later
descriptions would mix this starting point with first reactions to
agents, which are still rare because programmes are mostly revised only when they are reaccredited every few years. About these modules we ask three questions.
\begin{enumerate}
\item[RQ1] What do the modules state as their intended learning outcomes,
  at which levels and for which kind of work?
\item[RQ2] To what extent do the programmes state the competence of
  turning a practical need into the goal of an analysis?
\item[RQ3] Which forms of teaching and examination do the modules state?
\end{enumerate}

First, in 59\,\% of the modules that state a product as an aim, no outcome asks
for evaluating or interpreting a result, and the comparison with a naive baseline, such as always predicting the mean, is named as an outcome in no module (RQ1). Second, deriving the goal of an analysis from a practical need is stated in 15\,\% of the programmes (RQ2). Third, a quarter of the modules require
no practical work that students have to pass (RQ3). From the position and these findings we derive
principles for practical work in which students use an agent that the
university provides.

\section{Related Work}\label{sec:related}

Most of what computing education knows about language models in
teaching comes from the time before agents, when the models were used as
chat assistants. Once GPT-4 had passed the assessments of Python courses
in 2023 \cite{savelka2023}, several surveys mapped the consequences for teaching
\cite{prather2023,denny2024}. This work mostly
asks how students acquire the existing competences when the tool is
present, and it rarely asks whether the competences themselves should
change. About students who work with agents little is known. In a
think-aloud study they rarely analysed or edited the code that the agent
had written \cite{geng2026}.

Much of the literature on assessment treats generative AI as a problem
of validity, which a change in what is assessed can restore
\cite{dawson2024,corbin2025}. Curriculum recommendations
such as CS2023 \cite{kumar2024} and frameworks for AI literacy
\cite{long2020} state what should be taught, but they treat AI mainly as
a subject of teaching. Closest to our question is a paper that
asks what is essential to teach in ML. It proposes five threshold
concepts, among them that ML is an empirical science in which evaluation
is central, and it observes that students can apply methods by following
ritual formulas without understanding them \cite{zhang2026}. The paper
does not consider agents, and it does not examine what courses state as
their outcomes. We know of no study that measures what ML courses claim
to build, and of none that compares these claims with the competences
that are needed when an agent does part of the work.

\section{Which Competences Are Needed}\label{sec:change}

Applying methods, the outcome that most modules state
(Sec.~\ref{sec:census}), and implementing them are the part of the work that agents supply. Given a task description and
the data, an agent can carry out a machine-learning task from start to
finish \cite{chan2024}. What the agent delivers is, however, not necessarily
correct. In a study of agents on data-science tasks most pipelines
contained a methodological failure such as data leakage, and leakage went
together with better scores \cite{li2026}. A first task therefore remains with a person, since somebody has
to notice when the result cannot be right. Checking in this sense means
asking whether a reported prediction error is plausible against a naive baseline,
whether a result that is too good has a cause such as leakage, which error
is to be expected on new data, and whether the report says what the code
did. It does not mean computing the usual measures of quality, which the
agent computes as well.

A second task
lies before the agent starts. If the goal is left open, the agent settles
it as well, but without anyone having decided it, and since runs of the
same agent on the same task take different paths \cite{bjarnason2026}, a
second run may settle it differently. Somebody therefore has to set the
goal. A third task follows from the fact that a result is used by people
who did not take part in the work, for instance a client who acts on a
forecast. They can neither set the goal nor repeat the check themselves,
so that somebody has to answer for the result to them, which means
explaining how it came about and defending it when it is questioned.
We call the ability to do so \emph{answerability}.
These three tasks are what we call \emph{judging}: setting the goal of an
analysis, checking whether its result can be right, and answering for the
result to those who rely on it.

The answer to the question which competences a course should build depends
on four assumptions. The first is that agents can apply methods, as described above. The second is that most graduates
will work with agents, and that they will have to direct them, to check
what they deliver and to answer for the result. In software development,
the field in which agents spread first, experienced developers were
observed to plan the work beforehand and to validate what the agent
delivers \cite{huang2025}. The third assumption is that judging
requires understanding the methods behind a result. To check a result
and to answer for it, one has to know why it looks as it does, what one
can expect of it and which decisions would change it. This does not necessarily require
knowing every detail of a method. One need not know how the optimisation
problem of a support vector machine is solved, but without a rough idea of
what the kernel and the regularisation parameter do, which set how closely the model fits the training data, one can neither explain nor defend the model.  The fourth assumption is that a module has a fixed
amount of time, since its credit points fix the workload of the students.

The position follows from these assumptions in three parts.
\emph{Understanding stays}, because by the third assumption judging rests
on it. \emph{Producing shrinks}, because by the first assumption the agent
supplies the skills of carrying out an analysis. \emph{Judging grows},
because by the second assumption graduates will have to carry out its
three tasks. Since the
time of a module is fixed, the time that judging needs has to be taken
from somewhere else. Where a module practises skills that the agent
supplies, the time can be taken from this practice, and we come back to
modules without such practice in Sec.~\ref{sec:discussion}.

The comparison with the pocket calculator is usually made to say that a
tool does no harm \cite{hembree1986}, but it also illustrates the three
parts of the position. When calculators became available, fast
calculation by hand lost most of its value, estimating a result in one's
head gained value, because the estimate catches an error by a factor of
ten, and knowing what an integral is kept its value, since both of the
others rest on it. In ML, carrying out the steps of an analysis loses
value, noticing that a reported error is too good to be true gains value,
and knowing what a test set is for remains the basis of both. Where the
agent differs from the calculator, the difference strengthens this
reading. A calculator carries out a fixed procedure, and its answer is right
whenever the input is right. An agent chooses the steps of an analysis
itself, it can be wrong when the task was stated correctly, and two runs can end differently. The check
therefore weighs more than it did with the calculator, and the other two
tasks have no counterpart in the comparison, since a calculator neither
sets a goal nor has to be answered for.

The statement that producing shrinks invites the objection that
understanding comes from doing. The objection has a basis, since students in courses with active learning do better in examinations than students in lecture courses \cite{freeman2014}.
Our answer is to distinguish producing as a learning outcome from
producing as a learning activity. What shrinks is producing as an
outcome, that is, a skill which the course aims at for its own sake. An
example is the skill of writing vectorised code so that a computation
runs fast, which takes considerable practice to learn and which an agent
supplies. The activity through which knowledge about a method is acquired
cannot be handed over in the same way. A person who is to question the
method that an agent has chosen needs a repertoire of alternatives and
has to know under which conditions each of them fails. Knowledge of this
kind comes from having worked with methods.

This raises the question at which level of abstraction one has to work with a method,
and we argue that what the student does at a level matters more than the
level itself. In ML a student can be active at several levels. From the lowest to the highest, a method
can be implemented in a low-level language such as C, written down in pseudocode,
taken from a library and tuned, or used through an agent in a project
whose result the student then has to explain. Implementing a method oneself thus ceases to be an aim and remains one means among others, and in our view only the lowest level can be excluded as a means, since the effort that goes into the details of a
programming language distracts from the method. At the other levels, the
difference lies in the activity. In an experiment with students who worked with an agent,
forms of interaction that cost little effort, such as accepting edits
automatically, went together with a lower comprehension of the code
\cite{balepur2026}. Using an agent can thus be as passive as listening to
a lecture, namely when the student agrees to each step that the agent
proposes without really reading it. In the terms of the ICAP framework \cite{chi2014}, explaining code that an agent has written, predicting how it behaves and making it fail are generative activities, although the student has not written the code. A course can therefore not rely on the use of an agent to produce
understanding by itself, and it has to arrange the work in such a way
that students generate something of their own, as Sec.~\ref{sec:lab}
describes. Whether such activity suffices for the understanding on which
judging rests is a question that research on ML education has yet to
answer.

A second objection is that better agents will take over the judging as
well. There are two reasons why it remains with a person. The first
concerns the goal, and it does not depend on how capable the agents
become. In practice the goal of an analysis is rarely given. Studies of
data-science projects describe it as something that is negotiated and
that changes during the project \cite{passi2019,nahar2022}. An agent settles
an open goal, but nobody has then decided which
trade-off is acceptable. An organisation gives such decisions to a
person who can be held responsible. Responsibility of this
kind presupposes knowledge, because a person who lacks the knowledge to
intervene would only take the blame \cite{elish2019}. The
second reason concerns the check. The agents tested in 2025 reported invalid results, often after a run had failed \cite{chen2025}, and later agents may do better. A
second agent can also do part of the checking. Somebody still has to
commission the check and has to decide what holds when two checks
disagree, and this part does not go away with better agents.

A third objection is that evaluating results should always have been
taught. We agree, and the census shows that it was rarely stated as an aim (Sec.~\ref{sec:census}). What agents change is the pressure. As long as students produced a
result themselves, part of the check came with the work, since whoever
writes every step sees the data, and many errors made the result worse
and were noticed for that reason. An agent delivers a finished result,
and an error such as leakage makes it look better \cite{li2026}. What was a gap before becomes a failure that nobody notices. This also
separates ML from programming. A program can be tested against its
specification. An ML task can be posed in the same way, with prepared data
and a required score on held-back data, and an agent works well against
such a target. Such tasks are common in courses but rare in professional practice,
where the goal and the evaluation are left open, and there a flawed
analysis passes and scores better. Where the content of a course is
programming itself, the agent supplies much of what is taught, so that
the change may concern whole modules. In ML, carrying out the steps was
always only one part beside the methods and their evaluation, and the
change lies within the module.

\section{Do the Modules Prepare for Judging?}\label{sec:census}\label{sec:reading}

The census shows the starting point from which the courses have to
change. In the European Higher Education Area a degree programme is built
from modules. The handbook of a programme describes every module by its
intended learning outcomes, which are given separately from its contents,
and by its teaching forms and forms of examination. It is the one
document in which a programme commits itself in writing, and we therefore
use the descriptions of the modules to answer RQ1 and RQ3, and the
handbooks as a whole to answer RQ2. A description can answer such
questions through what its outcomes state, what none of them states, and
what the module requires students to pass.  We take Germany as an example, where a
central accreditation council sets the rules for all programmes. Its
higher education institutions are listed in one register, so that a
census is possible where one would otherwise have to draw a sample.

The census covers the introductory modules on ML and AI that are
mandatory or core electives at public institutions. Because the census is
to show the starting point before agents, we kept only descriptions from
before they became widely available in 2025, which are those dated up to
2024, and newer ones if the programme existed before 2025 and the module
shows no later content. This gives 224 modules from 134 institutions.

The learning outcomes of each module were split into single statements,
each with one action on one object, which gives 1,890 statements. Each
statement was assigned a level of the revised Bloom taxonomy
\cite{anderson2001}, its action, for example apply, implement, select or
evaluate, and its object, such as a family of methods or a stage of the
workflow. The contents of each module were coded for the objects they
name. The 100 modules that have ML as their main subject name a median of
five families of methods in their contents.

Beside its Bloom level, each statement has a kind of work, which follows from the action, and we distinguish three kinds. \emph{Knowing} covers knowing what a method is, explaining how it
works, calculating or deriving by hand, and knowing its properties and
limits. \emph{Producing} covers the outcomes whose result is an artefact,
such as code, a trained model or prepared data. These are applying and
implementing methods, building a model, designing a solution, preparing
and exploring data, tuning and deployment. We call the third kind
\emph{appraising}. It covers formulating a problem, selecting and
comparing methods, and evaluating and interpreting results, as far as
learning outcomes state them. The three kinds correspond roughly to the
three parts of the position. Appraising and judging, however, overlap
only in part. A module that asks students to compute the accuracy of a
model states an outcome of evaluating, but not a check in the sense of
judging, since leakage inflates this very number. Statements that fall
under none of the three kinds concern competences that are not specific
to ML, such as communication and teamwork.

\begin{figure}[t]\centering
\includegraphics[width=0.62\textwidth]{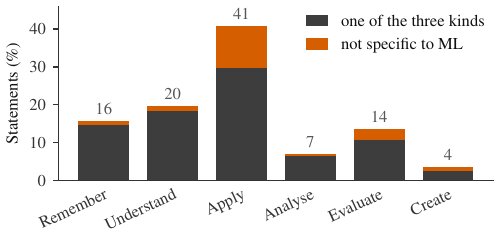}
\Description{Bar chart of the share of statements at each of the six Bloom levels: remember 16 per cent, understand 20, apply 41, analyse 7, evaluate 14, create 4. The part of each bar that belongs to none of the three kinds of work is set apart; it is about a quarter of the bar at the level apply and small at the other levels.}
\caption{Share of the statements of 224 introductory ML and AI modules at
each Bloom level, with the statements set apart that belong to none of
the three kinds of work; ten of the 1,890 statements name only a topic
and have no level.}\label{fig:levels}
\end{figure}

\begin{figure}[t]\centering
\includegraphics[width=0.62\textwidth]{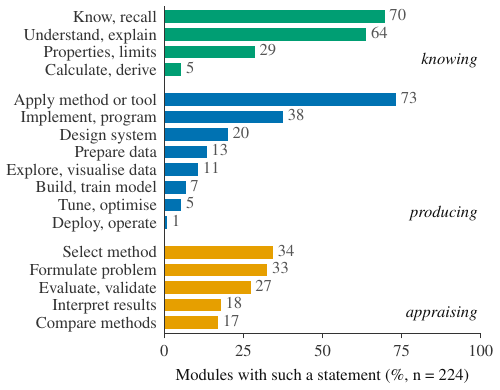}
\Description{Horizontal bar chart of the share of the 224 modules that state each action, in three groups. Knowing: know or recall 70 per cent, understand or explain 64, properties and limits 29, calculate or derive 5. Producing: apply a method or tool 73, implement 38, design a system 20, prepare data 13, explore data 11, build or train a model 7, tune 5, deploy 1. Appraising: select a method 34, formulate a problem 33, evaluate 27, interpret results 18, compare methods 17.}
\caption{What the modules ask students to do: share of modules with at
least one statement of each action, grouped by the kind of work
(n = 224). Actions that are not specific to ML are left out.}\label{fig:actions}
\end{figure}

The profile leans towards the lower levels (Fig.~\ref{fig:levels}). The
level \emph{apply} holds 41\,\% of the statements. By kind of work, 35\,\% of the
statements concern knowing, 29\,\% producing and 19\,\% appraising, while
the remaining 17\,\% fall under none of the three kinds. At the level of
the modules, applying a method is the action that most of them state
(73\,\%, Fig.~\ref{fig:actions}).

At first sight the modules thus contain part of what the position asks
for, since one in five statements concerns appraising. Almost three in
four modules state at least one outcome of this kind, yet within a module
these statements have a median share of 16\,\%. We therefore asked three questions of the coded statements.

The first question is whether the modules that state an outcome of
producing ask for evaluating at all. Where a trained model or prepared
data is the aim, the question whether the result is any good lies
closest. Of the 224 modules, 203 state at least one outcome of the kind
producing. In 120 of these, which is 59\,\%, no outcome asks for
evaluating or interpreting a result, not even in the wide sense that
includes computing the usual measures of quality. These descriptions set
a product as an aim without stating that it is to be evaluated in any
form.

The second question is what the modules ask students to appraise. Two
of the tasks of judging, setting the goal and checking the result, belong
to the analysis itself, and the choice of a method lies between them. An
agent makes this choice as part of a task \cite{chan2024}, and the person
has to be able to question it. Choosing a suitable method and formulating
a problem are the most frequent actions of this kind
(Fig.~\ref{fig:actions}), and choosing a method is stated more often than
evaluating a model. The code for formulating a problem is wide. It
includes structuring a given problem and assigning it to a type of
learning task, and the narrower competence of deriving a goal from a
practical need is the subject of RQ2. Ten modules state the whole way
from the problem to an evaluated result, that is, formulating a problem,
selecting a method and evaluating or interpreting a result. Since
formulating is coded in this wide sense, this is an upper bound for the
modules that lead from a goal to a check.

The third question is what the evaluation consists of in the modules
that state it. For this we read the 126 statements that were coded with
the action of evaluating or interpreting. Most of
them ask students to determine the quality of a model with the usual
measures or, in general terms, to interpret the results. Determining the
usual measures is not a check in the sense of judging, since the agent
computes them as well, and the general statements do not say what kind of
interpretation is meant. Statements that ask students to doubt a result
are much rarer. In about a dozen modules students are expected to
question results or data critically. A keyword search for the basic
concepts of a check points in the same direction. The comparison with a
baseline is named in the learning outcomes of no module and in the
contents of two. Overfitting is named in the outcomes of one module and
in the contents of 16, and test data or cross-validation in the outcomes
of none and in the contents of 12. The counts suggest that baselines, overfitting and
held-out data appear at most as topics of the contents and hardly ever as
something a student should be able to do.

A learning outcome reaches only the students who take the module, and
about half of the census modules are core electives. Of the 192 Bachelor
programmes whose handbooks we collected, 85 have a mandatory introductory
module on ML or AI. In 41 programmes, about a fifth of the 192, such a
mandatory module states an outcome on evaluating or interpreting a
result. Only in these programmes does the introduction to ML ask every
student to evaluate a result.

The competence of turning a practical need into the goal of an analysis
need not be taught in the ML module. It could as well be part of
requirements engineering, of project management or of a project module,
and what graduates can do depends on the programme and not on a single
module. For RQ2 we therefore take the programme as the unit. Of the 192
programmes, 157 contain a census module, and the others have no
introductory module or share it with another programme. We searched the
full texts of these 157 handbooks for keywords and coded the passages
found by the competence they state.

Requirements engineering is stated in 89\,\% of the programmes and
project management in 90\,\%. Deriving the goal of an analysis from a
practical need was found in 15\,\% of the programmes, which are 24 of the
157, and in most of these cases inside an ML or data-science module and
not in the modules on requirements or projects. Even if the search has
missed passages, the distance between these shares is large. Nearly all
programmes commit themselves to specifying what a piece of software has
to do, and few commit themselves to specifying what an analysis has to
achieve.

For RQ3 the teaching forms and the forms of examination of the 224
modules were coded as well. Among the teaching forms the handbooks
distinguish the exercise, which accompanies the lecture, from the lab, by
which they mean supervised practical sessions. A module is usually graded
by one examination. Work in an exercise or lab, where it is required,
has to be passed as a condition for it. Table~\ref{tab:forms} gives the
results.

\begin{table}[t]\centering\small
\caption{Teaching and examination forms stated (\% of modules).}\label{tab:forms}
\begin{tabularx}{0.78\textwidth}{@{}Xr@{\hspace{1.2em}}lr@{}}
\toprule
Exercise named & 74 & Written examination named first & 59 \\
Lab named & 30 & Oral examination permitted & 32 \\
Project named & 8 & Exercise or lab work has to be passed & 32 \\\midrule
\multicolumn{3}{@{}l}{(a) Neither lab nor project, examination written or oral} & 41 \\
\multicolumn{3}{@{}l}{(b) As (a), and no exercise work has to be passed} & 25 \\
\bottomrule
\end{tabularx}
\end{table}

Where a description permits several forms of examination, we take the
one that is named first as the regular one. The most frequent combination
is a lecture with an exercise and a written examination as the regular
form (99 modules or 44\,\%, not a row of Table~\ref{tab:forms}).

For the position of this paper it matters whether a module contains work
that students have to do. Rows (a) and (b) of Table~\ref{tab:forms}
describe two sets of modules. In the 91 modules of row (a), which are
41\,\%, the description names neither a lab nor a project, and the
examination is written or oral. In 34 of them work in an exercise has to
be passed. In the other 57, a quarter of all modules, no exercise work
has to be passed either. We call these 57 the modules without binding practical work. Their descriptions require and examine nothing that a student produces, although 47 of the 57 offer an exercise. A module that names a lab or a project, or is examined in another form, counts as having such work.

A written examination of a few hours cannot show how a student sets the
goal for an agent, and checking a real result needs the code, the log and
the data, and more time than such an examination has. A student can
show answerability only where there is work of their own, so that an
oral examination in a module without required work cannot examine it. In the 57 modules without binding practical work nothing in
the description therefore obliges a student to practise judging. These
modules need practical work that students have to pass. In the 34 further
modules of row (a), exercise work has to be passed, and the exercise can
take this role.

Taken together, the descriptions say little about judging. Deriving the
goal of an analysis from a practical need was found in the handbooks of
24 of the 157 programmes, and checking a result in the sense of doubting
it in the outcomes of about a dozen of the 224 modules. In the census answerability falls under
communication. Five modules ask students to defend or justify their own
solutions or results, and 23 ask them to present or discuss results,
which comes close to answering only when somebody questions what is
presented. In a quarter of the modules, finally, nothing obliges students
to practise these tasks.

\section{Consequences for Practical Work}\label{sec:lab}

Where a module has practical work that students have to pass, the
position of Sec.~\ref{sec:change} becomes concrete, because only there do
students work on something of their own that they can check and answer
for. In this section we call such work a \emph{lab}, whether it is a lab
or an exercise with binding assignments. We mean supervised sessions with an assignment. We derive five principles, which are
marked D1 to D5 in the text. A lecturer first has to decide which tools
are allowed, and there are three forms that such a lab can take.

The first form is a lab that is closed off, without network access and
without the students' own devices. Such a lab is fair, and its result
says something about the student. It says something about work without an agent, however, which graduates will rarely meet again, and it leaves little room for judging. The second form is open, so that students work on the
assignment with whatever tools they like. This is realistic, but the
tools are then whatever each student can pay for, from an expensive model
near the frontier down to none \cite{freeman2025,beckman2025}, and nobody
can say who or what did the work. We therefore propose a third form. It
is closed off like the first one, with the exception that the university
provides an agent, and the same agent for all students (D1). This agent
is defined by what the university can give to everybody, and it need not
be the strongest one available.

Equal access alone does not make the assessment valid, since the
submission may still show what the agent can do. If a tool can produce
the product that is assessed, the result no longer supports a conclusion
about the student \cite{dawson2024,messick1995}. Because of this we
propose that passing the lab, or part of its grade where a lab is graded,
depends on a short discussion without the agent (D2). In this discussion
the student explains what was decided in the work and why, and says what
would change if an assumption did not hold. The questions can be prepared
from the submission itself, for example why a certain baseline was
chosen, which error is to be expected on new data, or what the result
would look like without a certain input variable. Here the student answers for
the result, which is the third task of judging, so that the discussion
examines answerability directly. The oral form as such is
familiar, since an oral examination is among the permitted forms in about
a third of the census modules. What is new is its subject, the student's
own work, and the time that it costs the staff has to be planned in the
staffing of the module.

An assignment for such a lab has to leave the student something that the
agent does not supply (D3). The natural candidates are questions that the
task description does not answer and that an agent therefore settles
silently. Examples are which information is available at the moment of a prediction, with which naive baseline a result has to be compared, and
which error one can honestly expect on new data. If the discussion asks
about the same questions, the assignment trains what is examined
\cite{biggs1996}. What an assignment leaves to the student depends on the
agent that is provided. An assignment on which this agent alone would pass leaves nothing to the student, and one far beyond it leaves the student with a
tool that does not help. The assignment should therefore lie just beyond
what the provided agent reaches, and since this point cannot be derived
by argument, it has to be measured by letting the agent work on the
assignment alone and assessing its result like a submission.

Setting the goal, the first task of judging, needs one further step. An
assignment normally states the goal, and the work of the student then
lies in such questions and in the check. This suits early assignments,
but it never asks students to do what the census found in few
programmes. A series of assignments can therefore hand the goal over to
the student step by step (D4). A later assignment may state the task and
leave its purpose open, and a last one may give the request of a client
in the client's own words. The student then has to decide which data,
which metric and which baseline turn the need into a goal, and the
discussion examines this decision.

All this asks for more judging in the same number of hours. Within the
lab the time comes from the routine steps that the agent takes over (D5).
An assignment can therefore be complete and lead from raw public data to
a report, and students can compare several methods or remove an input variable and observe what happens, which was hardly possible as long as they had
to write every step themselves. Using an agent does not build
understanding by itself, and the lab therefore has to make students
generate something of their own. What remains of implementing a method in order to understand it is the activity: the agent can write
the code of a method, and the student explains it, predicts how it
behaves and constructs a case in which it fails.

\section{Discussion and Conclusion}\label{sec:discussion}

With regard to RQ1, the modules mostly state that students know methods
and apply them, and the check of a result in the sense of doubting it is
hardly stated. With regard to RQ2, nearly all programmes state
requirements engineering for software, and we found the derivation of a
goal for an analysis in 15\,\% of them. With regard to RQ3, the most
frequent form of a module is a lecture with an exercise and a written
examination, and a quarter of the modules are without binding practical work.

The census has several limitations. First, it covers one country. The
form of its module descriptions is shared across the European Higher
Education Area, but the content of ML courses may differ elsewhere. The shares we report should therefore not be read as shares for other
countries. The position itself does not depend on the country,
because it starts from what agents do, and the census shows the starting
point in one country. A module description states an
intention, so the census shows what the programmes commit themselves to
and not what is taught in the classroom. The quarter of modules without
binding practical work is counted from what the descriptions require. Single shares depend on how the descriptions were coded, whereas the large differences, such
as the one between the actions of applying and of evaluating, are
unlikely to depend on it. Finally, the search for RQ2 gives lower bounds,
because a keyword search can miss passages. What agents can do changes
quickly, so that every statement about current agents carries a date.

For a lecturer the position leads to a few steps. The check
of a result against a baseline and the honest estimate of an error can be
made explicit learning outcomes. A module that has a lab, or an exercise
with binding assignments, can let students work there with one agent that
the university provides, and can let passing depend on a discussion
without it. A module without binding practical work first needs it, and
here the time cannot be taken from required practice, because the module
has none. One option is to treat the canon of methods by example. The
modules that have ML as their main subject name a median of five families
of methods in their contents (Sec.~\ref{sec:census}). A derivation or a proof
can be worked through for some of these methods and a careful practical
study carried out for some, while the others are covered as far as a
student needs in order to know when they apply and when they fail. What students need in order to judge remains in this way, and what is reduced is the depth in
which every single method is treated. In the work on threshold concepts,
on which the proposal for ML cited in Sec.~\ref{sec:related} builds, this
is called a ``less is more'' approach to the curriculum
\cite{cousin2006}. Another option is to place practical work on ML in a project module
next to a theoretical ML module, at the price that not every student will
work on ML there. The place where students learn to
turn a need into the goal of an analysis likewise has to be decided for
the whole programme, since it need not lie in the ML module and we found it in few programmes.

The census describes the modules before agents became available. If it
is repeated, it can show whether the stated outcomes and the forms of
teaching and examination have changed, since it provides the starting
point against which such a change can be measured. What happens when
students work with a provided agent has to be answered empirically, with
agents and with people, including whether an assignment can be placed
just beyond the reach of the agent and how students and the agent work
together on it. The agent may
write the code, but the student has to be able to say whether its result
can be right and to answer for it.

\section*{Data Availability}
The coded data of the census are available on Zenodo \citep{frochte2026census}
under the DOI \href{https://doi.org/10.5281/zenodo.25334502}{10.5281/zenodo.25334502}.
The tables contain the codes per module, the codes of each single statement of
the learning outcomes, the textbooks listed, and the three
competences that were searched in the whole handbook. For every programme the
address is given from which its handbook was retrieved.

\bibliographystyle{unsrtnat}

\begin{thebibliography}{29}
\providecommand{\natexlab}[1]{#1}
\providecommand{\url}[1]{\texttt{#1}}
\expandafter\ifx\csname urlstyle\endcsname\relax
  \providecommand{\doi}[1]{doi: #1}\else
  \providecommand{\doi}{doi: \begingroup \urlstyle{rm}\Url}\fi

\bibitem[Chan et~al.(2025)Chan, Chowdhury, Jaffe, Aung, Sherburn, Mays,
  Starace, Liu, Maksin, Patwardhan, Weng, and M{\k{a}}dry]{chan2024}
Jun~Shern Chan, Neil Chowdhury, Oliver Jaffe, James Aung, Dane Sherburn, Evan
  Mays, Giulio Starace, Kevin Liu, Leon Maksin, Tejal Patwardhan, Lilian Weng,
  and Aleksander M{\k{a}}dry.
\newblock {MLE-bench}: Evaluating machine learning agents on machine learning
  engineering.
\newblock In \emph{International Conference on Learning Representations (ICLR
  2025)}, 2025.
\newblock URL \url{https://arxiv.org/abs/2410.07095}.

\bibitem[{Stack Overflow}(2025)]{stackoverflow2025}
{Stack Overflow}.
\newblock 2025 developer survey: {AI}, 2025.
\newblock URL \url{https://survey.stackoverflow.co/2025/ai}.
\newblock 31,877 respondents answered the question on AI agents. Accessed
  December 2026.

\bibitem[Li et~al.(2026)Li, Xia, Gomm, Santos, Wolff, and Hulsebos]{li2026}
Xue Li, Hongqian Xia, Daniel Gomm, A{\'e}cio Santos, Cornelius Wolff, and
  Madelon Hulsebos.
\newblock The silent failures in agentic data science.
\newblock arXiv preprint arXiv:2610.14115, 2026.

\bibitem[Savelka et~al.(2023)Savelka, Agarwal, An, Bogart, and
  Sakr]{savelka2023}
Jaromir Savelka, Arav Agarwal, Marshall An, Chris Bogart, and Majd Sakr.
\newblock Thrilled by your progress! {Large} language models ({GPT-4}) no
  longer struggle to pass assessments in higher education programming courses.
\newblock In \emph{Proceedings of the 2023 ACM Conference on International
  Computing Education Research -- Volume 1 (ICER '23)}, pages 78--92. ACM,
  2023.
\newblock \doi{10.1145/3568813.3600142}.

\bibitem[Prather et~al.(2023)Prather, Denny, Leinonen, Becker, Albluwi, Craig,
  Keuning, Kiesler, Kohn, Luxton-Reilly, MacNeil, Petersen, Pettit, Reeves, and
  Savelka]{prather2023}
James Prather, Paul Denny, Juho Leinonen, Brett~A. Becker, Ibrahim Albluwi,
  Michelle Craig, Hieke Keuning, Natalie Kiesler, Tobias Kohn, Andrew
  Luxton-Reilly, Stephen MacNeil, Andrew Petersen, Raymond Pettit, Brent~N.
  Reeves, and Jaromir Savelka.
\newblock The robots are here: Navigating the generative {AI} revolution in
  computing education.
\newblock In \emph{Proceedings of the 2023 Working Group Reports on Innovation
  and Technology in Computer Science Education (ITiCSE-WGR '23)}, pages
  108--159. ACM, 2023.
\newblock \doi{10.1145/3623762.3633499}.

\bibitem[Denny et~al.(2024)Denny, Prather, Becker, Finnie-Ansley, Hellas,
  Leinonen, Luxton-Reilly, Reeves, Santos, and Sarsa]{denny2024}
Paul Denny, James Prather, Brett~A. Becker, James Finnie-Ansley, Arto Hellas,
  Juho Leinonen, Andrew Luxton-Reilly, Brent~N. Reeves, Eddie~Antonio Santos,
  and Sami Sarsa.
\newblock Computing education in the era of generative {AI}.
\newblock \emph{Communications of the ACM}, 67\penalty0 (2):\penalty0 56--67,
  2024.
\newblock \doi{10.1145/3624720}.

\bibitem[Geng et~al.(2026)Geng, Shah, Li, Mulla, Swanson, Soosai~Raj, Zingaro,
  and Porter]{geng2026}
Francis Geng, Anshul Shah, Haolin Li, Nawab Mulla, Steve Swanson, Gerald
  Soosai~Raj, Daniel Zingaro, and Leo Porter.
\newblock Exploring student-{AI} interactions in vibe coding.
\newblock In \emph{Proceedings of the 28th Australasian Computing Education
  Conference (ACE '26)}, pages 45--54. ACM, 2026.
\newblock \doi{10.1145/3786228.3786236}.

\bibitem[Dawson et~al.(2024)Dawson, Bearman, Dollinger, and Boud]{dawson2024}
Phillip Dawson, Margaret Bearman, Mollie Dollinger, and David Boud.
\newblock Validity matters more than cheating.
\newblock \emph{Assessment \& Evaluation in Higher Education}, 49\penalty0
  (7):\penalty0 1005--1016, 2024.
\newblock \doi{10.1080/02602938.2024.2386662}.

\bibitem[Corbin et~al.(2025)Corbin, Dawson, and Liu]{corbin2025}
Thomas Corbin, Phillip Dawson, and Danny Liu.
\newblock Talk is cheap: why structural assessment changes are needed for a
  time of {GenAI}.
\newblock \emph{Assessment \& Evaluation in Higher Education}, 50\penalty0
  (7):\penalty0 1087--1097, 2025.
\newblock \doi{10.1080/02602938.2025.2503964}.

\bibitem[Kumar et~al.(2024)Kumar, Raj, Aly, Anderson, Becker, Blumenthal,
  Eaton, Epstein, Goldweber, Jalote, Lea, Oudshoorn, Pias, Reiser, Servin,
  Simha, Winters, and Xiang]{kumar2024}
Amruth~N. Kumar, Rajendra~K. Raj, Sherif~G. Aly, Monica~D. Anderson, Brett~A.
  Becker, Richard~L. Blumenthal, Eric Eaton, Susan~L. Epstein, Michael
  Goldweber, Pankaj Jalote, Douglas Lea, Michael Oudshoorn, Marcelo Pias, Susan
  Reiser, Christian Servin, Rahul Simha, Titus Winters, and Qiao Xiang.
\newblock \emph{Computer Science Curricula 2023}.
\newblock Association for Computing Machinery, New York, NY, USA, 2024.
\newblock ISBN 979-8-4007-1033-9.
\newblock \doi{10.1145/3664191}.
\newblock ACM/IEEE-CS/AAAI Joint Task Force on Computing Curricula (CS2023).

\bibitem[Long and Magerko(2020)]{long2020}
Duri Long and Brian Magerko.
\newblock What is {AI} literacy? {Competencies} and design considerations.
\newblock In \emph{Proceedings of the 2020 CHI Conference on Human Factors in
  Computing Systems (CHI '20)}, pages 1--16. ACM, 2020.
\newblock \doi{10.1145/3313831.3376727}.

\bibitem[Zhang et~al.(2026)Zhang, Migut, and Krijthe]{zhang2026}
Lisa Zhang, Gosia Migut, and Jesse~Hendrik Krijthe.
\newblock Proposing threshold concepts in machine learning.
\newblock In \emph{Proceedings of the 31st ACM Conference on Innovation and
  Technology in Computer Science Education V. 1 (ITiCSE 2026)}, pages 555--561.
  ACM, 2026.
\newblock \doi{10.1145/3803400.3809311}.

\bibitem[Bjarnason et~al.(2026)Bjarnason, Silva, and Monperrus]{bjarnason2026}
Bjarni~Haukur Bjarnason, Andr{\'e} Silva, and Martin Monperrus.
\newblock On randomness in agentic evals.
\newblock In \emph{ICLR 2026 Workshop on Agents in the Wild: Safety, Security,
  and Beyond}, 2026.

\bibitem[Huang et~al.(2025)Huang, Reyna, Lerner, Xia, and Hempel]{huang2025}
Ruanqianqian Huang, Avery Reyna, Sorin Lerner, Haijun Xia, and Brian Hempel.
\newblock Professional software developers don't vibe, they control: {AI} agent
  use for coding in 2025.
\newblock arXiv preprint arXiv:2512.14012, 2025.

\bibitem[Hembree and Dessart(1986)]{hembree1986}
Ray Hembree and Donald~J. Dessart.
\newblock Effects of hand-held calculators in precollege mathematics education:
  {A} meta-analysis.
\newblock \emph{Journal for Research in Mathematics Education}, 17\penalty0
  (2):\penalty0 83--99, 1986.
\newblock \doi{10.2307/749255}.

\bibitem[Freeman et~al.(2014)Freeman, Eddy, McDonough, Smith, Okoroafor, Jordt,
  and Wenderoth]{freeman2014}
Scott Freeman, Sarah~L. Eddy, Miles McDonough, Michelle~K. Smith, Nnadozie
  Okoroafor, Hannah Jordt, and Mary~Pat Wenderoth.
\newblock Active learning increases student performance in science,
  engineering, and mathematics.
\newblock \emph{Proceedings of the National Academy of Sciences}, 111\penalty0
  (23):\penalty0 8410--8415, 2014.
\newblock \doi{10.1073/pnas.1319030111}.

\bibitem[Balepur et~al.(2026)Balepur, Baumler, Chen, Choi, Rudinger, and
  Boyd-Graber]{balepur2026}
Nishant Balepur, Connor Baumler, Valerie Chen, Eunsol Choi, Rachel Rudinger,
  and Jordan~Lee Boyd-Graber.
\newblock {(Im)Paired} programming: Coding agents improve productivity but harm
  understanding.
\newblock arXiv preprint arXiv:2607.26375, 2026.
\newblock In-progress preprint.

\bibitem[Chi and Wylie(2014)]{chi2014}
Michelene T.~H. Chi and Ruth Wylie.
\newblock The {ICAP} framework: {Linking} cognitive engagement to active
  learning outcomes.
\newblock \emph{Educational Psychologist}, 49\penalty0 (4):\penalty0 219--243,
  2014.
\newblock \doi{10.1080/00461520.2014.965823}.

\bibitem[Passi and Barocas(2019)]{passi2019}
Samir Passi and Solon Barocas.
\newblock Problem formulation and fairness.
\newblock In \emph{Proceedings of the Conference on Fairness, Accountability,
  and Transparency (FAT* '19)}, pages 39--48. ACM, 2019.
\newblock \doi{10.1145/3287560.3287567}.

\bibitem[Nahar et~al.(2022)Nahar, Zhou, Lewis, and K{\"a}stner]{nahar2022}
Nadia Nahar, Shurui Zhou, Grace Lewis, and Christian K{\"a}stner.
\newblock Collaboration challenges in building {ML}-enabled systems:
  Communication, documentation, engineering, and process.
\newblock In \emph{Proceedings of the 44th International Conference on Software
  Engineering (ICSE '22)}, pages 413--425. ACM, 2022.
\newblock \doi{10.1145/3510003.3510209}.

\bibitem[Elish(2019)]{elish2019}
Madeleine~Clare Elish.
\newblock Moral crumple zones: {Cautionary} tales in human-robot interaction.
\newblock \emph{Engaging Science, Technology, and Society}, 5:\penalty0 40--60,
  2019.
\newblock \doi{10.17351/ests2019.260}.

\bibitem[Chen et~al.(2025)Chen, Xiong, Lu, Han, Deng, He, Wu, Li, Liu, and
  Hooi]{chen2025}
Hui Chen, Miao Xiong, Yujie Lu, Wei Han, Ailin Deng, Yufei He, Jiaying Wu, Yibo
  Li, Yue Liu, and Bryan Hooi.
\newblock {MLR-Bench}: Evaluating {AI} agents on open-ended machine learning
  research.
\newblock In \emph{Advances in Neural Information Processing Systems 38
  (NeurIPS 2025), Datasets and Benchmarks Track}, pages 131093--131141, 2025.
\newblock \doi{10.52202/085713-3945}.

\bibitem[Anderson and Krathwohl(2001)]{anderson2001}
Lorin~W. Anderson and David~R. Krathwohl, editors.
\newblock \emph{A Taxonomy for Learning, Teaching, and Assessing: A Revision of
  Bloom's Taxonomy of Educational Objectives}.
\newblock Longman, New York, 2001.

\bibitem[Freeman(2025)]{freeman2025}
Josh Freeman.
\newblock Student generative {AI} survey 2025.
\newblock HEPI Policy Note~61, Higher Education Policy Institute (HEPI),
  Oxford, February 2025.
\newblock URL
  \url{https://www.hepi.ac.uk/wp-content/uploads/2025/02/HEPI-Policy-Note-61.pdf}.
\newblock HEPI / Kortext AI Student Survey. Accessed 2026-11-07.

\bibitem[Beckman et~al.(2025)Beckman, Apps, Howard, Rogerson, Rogerson, and
  Tondeur]{beckman2025}
Karley Beckman, Tiffani Apps, Sarah~Katherine Howard, Claire Rogerson, Ann
  Rogerson, and Jo~Tondeur.
\newblock The {GenAI} divide among university students: {A} call for action.
\newblock \emph{The Internet and Higher Education}, 67:\penalty0 101036, 2025.
\newblock \doi{10.1016/j.iheduc.2025.101036}.

\bibitem[Messick(1995)]{messick1995}
Samuel Messick.
\newblock Validity of psychological assessment: {Validation} of inferences from
  persons' responses and performances as scientific inquiry into score meaning.
\newblock \emph{American Psychologist}, 50\penalty0 (9):\penalty0 741--749,
  1995.
\newblock \doi{10.1037/0003-066X.50.9.741}.

\bibitem[Biggs(1996)]{biggs1996}
John Biggs.
\newblock Enhancing teaching through constructive alignment.
\newblock \emph{Higher Education}, 32\penalty0 (3):\penalty0 347--364, 1996.
\newblock \doi{10.1007/BF00138871}.

\bibitem[Cousin(2006)]{cousin2006}
Glynis Cousin.
\newblock An introduction to threshold concepts.
\newblock \emph{Planet}, 17\penalty0 (1):\penalty0 4--5, 2006.
\newblock \doi{10.11120/plan.2006.00170004}.

\bibitem[Frochte(2026)]{frochte2026census}
J{\"o}rg Frochte.
\newblock {Introductory Machine Learning Modules in German Bachelor Programmes
  in Computer Science: Coded Module Descriptions}.
\newblock Zenodo, 2026.
\newblock URL \url{https://doi.org/10.5281/zenodo.25334502}.
\newblock Data set.

\end{thebibliography}

\end{document}